\documentclass[11pt, a4paper]{article}
\usepackage{booktabs}
\usepackage{url}
\usepackage{placeins}
\usepackage{setspace}
\usepackage{amsmath,amssymb,amsfonts}
\usepackage{multirow}

\usepackage{algorithm}  %% new one
\usepackage{algpseudocode} %% new one

\usepackage{graphicx,xcolor}
\usepackage{textcomp}
\usepackage{amsthm}
\usepackage{mathtools}
\usepackage{stfloats}
\usepackage{verbatim}
\usepackage{graphicx}
\usepackage{array}
\usepackage{cleveref}

\usepackage[caption=false,font=normalsize,labelfont=sf,textfont=sf]{subfig}

\usepackage{balance}

\newcommand{\copyrightnotice}{%
  \thanks{This is a Gold Open Access article made available under the CC-BY license. Published in \textit{Applied Soft Computing}. DOI: https://doi.org/10.1016/j.asoc.2026.117001}
}

\title{Adaptive Coordination of Nonlinear Model Predictive Control and Soft Actor-Critic for Multivariable Liquid Tanks\copyrightnotice}

\author{
    Chong-Zhi Xie$^{1}$, 
    Wei-Yu Chiu$^{2,}$\thanks{Corresponding author: weiyu.chiu@deakin.edu.au}, 
    Chien-Feng Wu$^{3}$ \\[1ex]
    \small $^{1}$Department of Electrical Engineering, National Tsing Hua University, Taiwan \\
    \small $^{2}$School of Information Technology, Deakin University, Australia \\
    \small $^{3}$Department of Electrical Engineering, National Taipei University, Taiwan
}

\date{} % Removes the date
\begin{document}
\maketitle

\begin{abstract}
This paper presents an adaptive control framework that combines Nonlinear Model Predictive Control (NMPC) and Soft Actor-Critic (SAC) for simultaneous liquid-level and temperature regulation in a coupled thermal-mixing tank system. A sigmoid-based error-dependent weighting mechanism dynamically blends the two controllers, increasing the contribution of SAC during transient responses and gradually shifting control authority toward NMPC as the system approaches the desired operating point. By integrating the complementary strengths of both approaches, the proposed framework exploits the constraint-handling capabilities of NMPC and the adaptive learning capabilities of SAC. Simulation results demonstrate superior overall performance compared with the benchmark controllers, achieving a water-level MAPE of 2.79\%, a settling time of 89 s, and zero temperature overshoot. Compared with standalone NMPC, the proposed method reduces settling time by approximately 40\%, while reducing disturbance sensitivity by 19.01\% relative to the NMPC-SAC configuration. These findings demonstrate the potential of the proposed approach to improve tracking accuracy, transient response, and robustness in multivariable process control.
\end{abstract}

\vspace{1ex}

\section{Introduction}

Modern process industries require control strategies that can maintain
product quality, operational efficiency, and reliable performance under
nonlinear dynamics, disturbances, and changing operating conditions
\cite{7438634,badgwell2018reinforcement}. Model predictive control (MPC)
has become an important industrial control methodology because it
optimizes future control actions over a finite prediction horizon while
accounting for operational constraints~\cite{LIN2025136249}. Nevertheless, its performance
depends on the quality of the prediction model, the computational
resources available for online optimization, and the suitability of the
chosen objective function \cite{MPC,hewing2020lbmpc}. Reinforcement
learning (RL), in contrast, can learn control policies from interaction
with a process and can accommodate complex control objectives that are
difficult to capture completely in a fixed model. However, RL introduces
its own challenges, including training-data requirements, exploration
during learning, and the need to establish safe and reliable closed-loop
behavior \cite{NIAN2020106886,dogru2024reinforcement,rlmpc2023}.
Consequently, combining predictive control with learning-based methods
has become an important direction in advanced process control.

Liquid storage and thermal-mixing tanks provide a useful application
for investigating these complementary approaches. Such systems involve
mass and energy balances, nonlinear outlet-flow relationships, and
interactions between inlet flows, liquid level, and temperature\cite{waterleveleq4, abdelsalam2025optimizing}.
In industrial mixing and thermal-management operations, a valve action
that changes the liquid inventory may also affect the temperature
response and the available thermal mixing dynamics
\cite{waterleveleq5,heatingsystems}. Therefore, controlling
liquid level and temperature simultaneously is more demanding than
regulating either variable independently. Conventional proportional-integral-derivative (PID) controllers remain attractive because of
their simple structure and ease of implementation
\cite{PIDwater,efheij2019comparison}. Nevertheless, their performance
in coupled nonlinear systems can depend strongly on tuning and
operating conditions, particularly when multiple outputs must track
changing setpoints.

MPC and nonlinear MPC (NMPC) address some of these challenges by
predicting process evolution and optimizing control actions subject to
state and input constraints. Predictive control has been investigated
for water-supply networks, coupled tanks, and multivariable processes
\cite{mpccontrol,NMPC1,waterleveleq3,NMPC4}. These studies establish
the relevance of predictive optimization to liquid-level regulation and
interacting process systems. However, conventional predictive control
remains dependent on the adequacy of the process model and the
computational tractability of its online optimization problem
\cite{MPC,hewing2020lbmpc}. Model--plant mismatch and unrepresented
disturbances may consequently reduce tracking performance. These
considerations motivate the investigation of learning-based components
that can complement, rather than simply replace, a predictive
controller.

RL has been investigated for a range of process-control problems,
including thermal processes, liquid tanks, and continuous-action
industrial applications \cite{7983780,spielberg2020deep,waterleveleq5,
waterleveleq7,ye2023optimization,PATEL2023108232}. In particular,
Soft Actor-Critic (SAC) uses an entropy-regularized actor--critic
framework and is suitable for continuous control actions
\cite{softactorcriticalgorithmsapplications}. Its stochastic policy
can learn coordinated actions for multiple actuators, making it a
candidate for regulating the inlet and outlet valves of a thermal-mixing
tank. Nevertheless, a learned policy does not automatically provide
the explicit constraint handling associated with a properly formulated
MPC controller, nor does successful training alone establish closed-loop
stability. These issues are especially important when the controlled
variables have different dynamic characteristics, as liquid level and
temperature do.

% \subsection{Literature Survey and State of the Art}

Table~\ref{tab:literature_survey} summarizes representative studies
relevant to this work. The comparison distinguishes the methods and
applications investigated in the cited literature from the specific
limitations that motivate the present study. The limitations listed
here identify issues not resolved by the cited study's stated scope;
they should not be interpreted as claims that the original methods
failed in their intended applications.

\begin{table*}
\centering
\caption{Literature survey of control approaches relevant to
multivariable liquid-tank regulation.}
\label{tab:literature_survey}
\small
\renewcommand{\arraystretch}{1.15}
\begin{tabular}{p{3.0cm} p{6.0cm} p{5.5cm}}
\hline
\textbf{Method / references} &
\textbf{Research Focus and Main Contribution} &
\textbf{Limitation Relevant to the Present Study} \\
\hline

PID control \cite{PIDwater,efheij2019comparison} &
Conventional feedback and process regulation, offering a simple
implementation and an established feedback-control structure. &
Performance depends on controller tuning and may deteriorate when
nonlinear coupling or operating conditions change. \\
\hline
MPC and NMPC
\cite{MPC,mpccontrol,NMPC1,waterleveleq3} &
Predictive control of constrained processes and liquid-tank systems,
using a process model to optimize future control actions and account
for input and state constraints. &
Model mismatch and online optimization requirements can affect
performance. The cited studies do not establish the specific adaptive
NMPC-SAC blending strategy proposed in this study. \\
\hline
RL for liquid-tank systems
\cite{waterleveleq5,waterleveleq7,ye2023optimization} &
Learning-based liquid-level or tank-system control, in which control
policies are learned through interaction with a process model or
environment. &
Applications and control objectives vary across studies. Simultaneous
liquid-level and temperature regulation using the proposed
error-dependent NMPC-SAC action blending remains to be evaluated. \\
\hline
Deep RL for process control
\cite{7983780,spielberg2020deep,PATEL2023108232} &
Learning-based control of nonlinear processes, providing data-driven
policies that can capture process behavior through training. &
Training requirements, exploration, and reliable constraint handling
remain important considerations. \\
\hline
MPC-guided RL \cite{MPCguided} &
Integration of predictive control and reinforcement learning, using
MPC to guide or support a learned controller. &
Relies on direct or heuristic control guidance during training without an error-dependent dynamic action-blending mechanism to dynamically coordinate NMPC and SAC authority during transient and steady-state transitions in coupled multivariable liquid systems. \\
\hline
Learning-based MPC and MPC--RL surveys
\cite{hewing2020lbmpc,rlmpc2023,dogru2024reinforcement} &
Reviews of learning-based predictive control and reinforcement learning
for process control, providing a broad methodological foundation for
integrating predictive optimization and learned policies. &
Focus on broad methodological taxonomies and theoretical frameworks rather than proposing or evaluating explicit error-dependent action-blending mechanisms tailored for coupled multivariable liquid systems. \\

\hline
\end{tabular}
\end{table*}

The state of the art is therefore not limited to independent MPC and
RL controllers. Existing research also investigates MPC-guided
reinforcement learning, learning-based predictive control, and
approaches in which predictive optimization supports learning or
constraint handling \cite{MPCguided,hewing2020lbmpc,rlmpc2023}.
Reviews of RL in process industries further demonstrate that learning
methods are being studied across a broad range of industrial control
and optimization tasks \cite{dogru2024reinforcement}. Thus, the
scientific question is not whether MPC and RL can be combined, but how
their respective control contributions should be coordinated for the
specific dynamics and objectives of the target process.

% \subsection{Research Gap and Proposed Approach}

Despite progress in MPC-RL integration, an important challenge remains for the application considered here: coordinating transient responsiveness and steady-state regulation when liquid level and temperature must be controlled simultaneously. NMPC can exploit a process model and explicitly handle constraints, whereas SAC can learn continuous control actions through interaction with the process. However, determining how their respective control contributions should be adjusted as the system moves between large tracking errors and near-setpoint operation remains an important design consideration. Fixed blending coefficients do not adapt to the instantaneous control condition, and existing MPC-RL architectures do not establish the effectiveness of the specific error-dependent coordination strategy considered here \cite{MPCguided,rlmpc2023}.

This study thus proposes an adaptive NMPC-SAC control framework that dynamically adjusts the relative contributions of the two controllers according to the normalized liquid-level tracking error. A sigmoid-based weighting mechanism increases SAC influence during transient operation and progressively shifts authority toward NMPC as the system approaches the desired operating condition. This provides a simple and interpretable coordination law while retaining the complementary advantages of learning-based adaptation and predictive constraint handling.
Meanwhile, both liquid level and temperature remain important control objectives, allowing the proposed framework to be evaluated in a coupled multivariable process. The effectiveness of this strategy is assessed by comparing its control performance and learning behavior with those of standalone NMPC, SAC, and other baseline controllers considered in this study.

The novelty claimed in this paper is specific to the adaptive
coordination law and its application, rather than to the general
combination of MPC and RL. The contributions are summarized as follows:

\begin{itemize}
    \item \textbf{Error-dependent coordination of NMPC and SAC:}
    A sigmoid-based weighting mechanism is used to blend the predictive
    control action and the SAC action according to the normalized
    liquid-level tracking error. This provides a state-dependent
    coordination rule instead of requiring a single fixed blending
    coefficient.

    \item \textbf{Joint level and temperature regulation:}
    The framework is formulated for a nonlinear liquid thermal-mixing
    process with three valve-control inputs and two coupled objectives:
    liquid-level tracking and temperature tracking. This enables
    evaluation of the proposed coordination mechanism in a
    multivariable continuous-action control problem.

    \item \textbf{Comparative evaluation of control performance:}
    The proposed method is evaluated against standalone NMPC, SAC,
    and additional controller baselines considered in this study.
    The comparison examines tracking behavior, transient response,
    steady-state fluctuations, and training convergence. These
    evaluations are intended to determine whether adaptive blending
    provides performance benefits over the selected alternatives.
\end{itemize}

The remainder of this paper is organized as follows. Section~2
describes the nonlinear liquid-tank model. Section~3 presents the SAC controller, NMPC formulation, and adaptive coordination mechanism. Section~4 reports the comparative simulation results, and Section~5 concludes the paper and discusses future work.

\section{SYSTEM MODELS}
This section presents a model based on mass conservation and energy conservation, which describes the dynamic behavior of water level and temperature in the tank. By adjusting the hot water inflow, cold water inflow, and outlet flow, the system can simultaneously regulate the water level and temperature, ensuring they remain at the desired setpoints.

\begin{figure}[h]
\centering
 \includegraphics[width=0.9\linewidth]{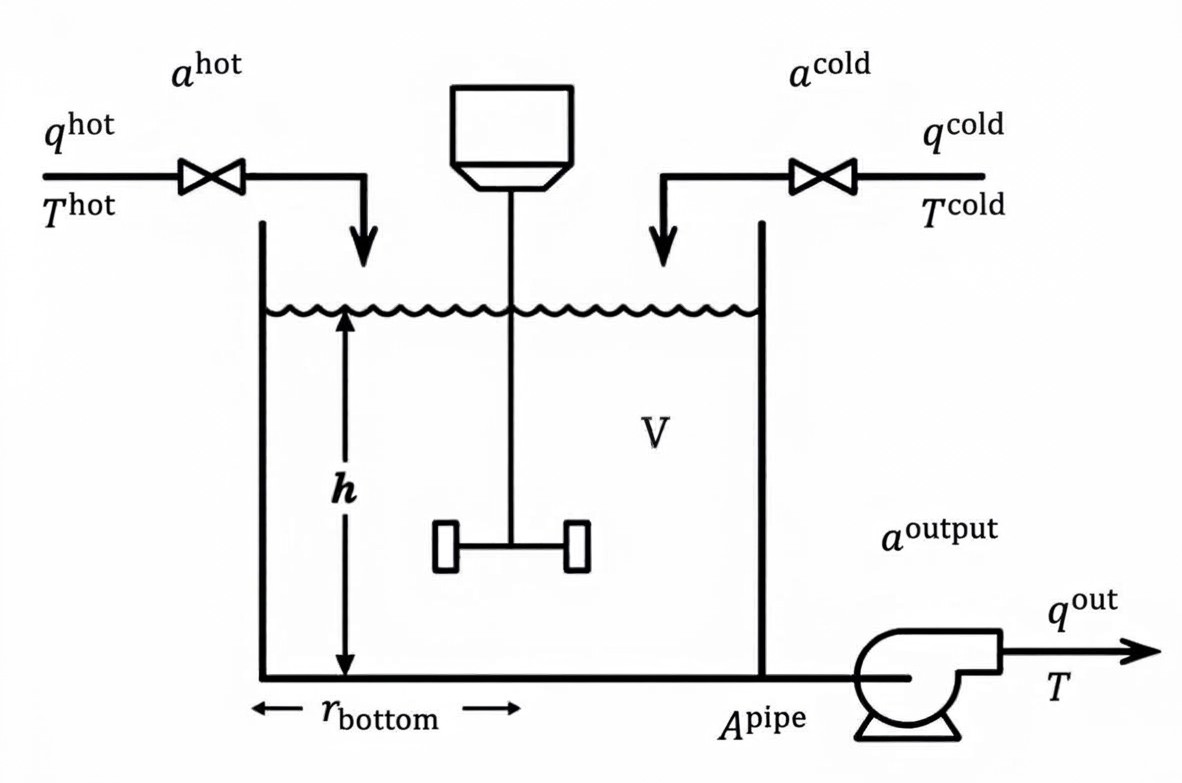}
  \caption{\label{fig:mixture tank}Water thermal mixing process~\cite{environment}.}
\end{figure}

The water thermal mixing process plant model is illustrated in Fig.~\ref{fig:mixture tank}~\cite{waterleveleq4, waterleveleq5}. These streams have physical parameters, which include the temperature of hot water $T^\mathrm{hot}$ and cold water $T^\mathrm{cold}$, the temperature of the outlet water mixture streams $T_k$ at time $k$ (all in $\,^\circ\mathrm{C}$) and the inflow rates of hot and cold water streams $q^{\mathrm{inflow}}_k$ (in $\mathrm{m}^3/\mathrm{s}$).
The control system regulates the water level and temperature by adjusting the flow rates of hot water, cold water, and the tank's output. It does this by adjusting the valve percentages, which correspond to the actions of the hot water valve $a^{\mathrm{hot}}$, cold water valve $a^{\mathrm{cold}}$, and output water valve $a^{\mathrm{output}}$.

By controlling the valve openings, the volumetric flow rates of hot and cold water can be regulated~\cite{waterleveleq7, waterleveleq8, level}. Let $q^{\mathrm{hot}}_k$, $q^{\mathrm{cold}}_k$, and $q^{\mathrm{out}}_k$ (in $\mathrm{m}^3/\mathrm{s}$) denote the volumetric flow rates of hot water, cold water, and outlet water, respectively. The variables $A^{\mathrm{pipe}}$ (in $\mathrm{m}^2$) and $h_k$ (in $\mathrm{m}$) represent the cross-sectional area of the outlet pipe  and the water level in the mixing tank, respectively. The flow rates are described by the following equations:
\begin{equation}\label{eq:v_hot}
q^\mathrm{hot}_k = a^\mathrm{hot}_k \times q^\mathrm{inflow}_k
\end{equation}
\begin{equation}\label{eq:v_cold}
q^\mathrm{cold}_k = a^\mathrm{cold}_k \times q^\mathrm{inflow}_k
\end{equation}
\begin{equation}\label{eq:v_out}
q^\mathrm{out}_k = a^\mathrm{output}_k \times A^\mathrm{pipe} \times \sqrt{2gh_k}
\end{equation}
where $g$ (in $\mathrm{m}/\mathrm{s}^2$) is the acceleration due to gravity.

Assuming that the tank has a cylindrical geometry, the total volume of the mixed water inside the tank
$V_k$ (in $\mathrm{m}^3$)
is given by
\begin{equation}\label{eq:cylindrical}
    V_k = \pi r_{\mathrm{bottom}}^2 h_k,
\end{equation}
where  $r_{\mathrm{bottom}}$ (in $\mathrm{m}$) is the radius of the tank's base.
Based on the conservation of mass (volume), the water volume evolves according to
\begin{equation}\label{eq:v_k}
    V_{k+1} = V_k + \Delta t \left(q^\mathrm{hot}_k + q^\mathrm{cold}_k - q^\mathrm{out}_k\right),
\end{equation}
where $\Delta t$ (in $\mathrm{s}$) denotes the sampling period.
By substituting the cylindrical volume expression in~\eqref{eq:cylindrical} into~\eqref{eq:v_k}, we obtain the discrete-time dynamics governing the water level~\cite{waterleveleq6}:
\begin{equation}\label{eq:h_k}
    h_{k+1} = h_k + \frac{\Delta t}{\pi r_{\mathrm{bottom}}^2}
    \left(q^\mathrm{hot}_k + q^\mathrm{cold}_k - q^\mathrm{out}_k\right).
\end{equation}

The temperature dynamics of the tank are derived from the conservation of mass and thermal energy. Assuming that no heat energy is lost during the mixing process, the discrete-time temperature dynamics are given by~\cite{environment}
\begin{align}\label{eq:temp_dynamics}
T_{k+1} &= T_k + \frac{\Delta t}{h_k \times \pi r^{2}_{\text{bottom}}} \big[ q^\mathrm{hot}_k T^\mathrm{hot} + q^\mathrm{cold}_k T^\mathrm{cold} \nonumber \\
&\quad - (q^\mathrm{hot}_k + q^\mathrm{cold}_k) T_k \big]. 
\end{align}
The detailed derivation of \eqref{eq:temp_dynamics} from the underlying mass and energy conservation principles is provided in the Appendix.

\section{Adaptive NMPC-SAC Control Strategy}

To achieve precise and simultaneous control of water level and temperature while maintaining reliable closed-loop performance and enabling rapid responses to environmental disturbances, this section proposes a control methodology based on a NMPC-oriented reinforcement learning framework with adaptive weighting parameters.
This hybrid approach enhances the system’s capacity to handle dynamic fluctuations, uncertainties, and stability concerns. The integration of these methodologies facilitates more effective management of dynamic variations, uncertainties, and nonlinearities, thereby achieving superior control performance within water tank systems.
\subsection{SAC algorithm}
This subsection provides a brief description of SAC. The SAC algorithm is an off-policy reinforcement learning algorithm based on the maximum entropy framework, designed to balance exploration and exploitation by maximizing both expected rewards and policy entropy.

The architecture consists of an actor network, $\pi_{\theta}$, which learns a stochastic policy $\pi_{\theta}(a \mid s)$ that generates an action distribution conditioned on the current system state.
 In this study, the policy is trained to control three valve operations to regulate water level and temperature. By incorporating entropy regularization, the policy encourages sufficient exploration, preventing premature convergence to suboptimal actions. The critic network consists of two Q-networks, $Q_{w1}$ and $Q_{w2}$, which estimate the state-action value function $Q(s,a)$ corresponding to different valve adjustments. These networks help reduce overestimation bias by selecting the minimum Q-value estimate during updates. Additionally, a target Q-network is employed to provide a slowly updated reference, stabilizing the training process. An adaptive temperature parameter $\alpha$ dynamically adjusts to balance policy entropy and reward maximization, ensuring that the agent maintains an appropriate level of exploration while optimizing performance. 
The SAC algorithm updates the actor network
by maximizing the expected Q-value while incorporating an entropy term to encourage diverse actions. The critic networks are trained by minimizing the Bellman error to accurately estimate the system's response to valve adjustments. By integrating entropy regularization with an actor-critic structure, SAC effectively learns to modulate the three valves to 
regulate water level and temperature effectively, demonstrating robust and efficient control in continuous action spaces.

The state variables of a liquid thermal mixing process comprise the set of variables that characterize the system's dynamic behavior at any given moment. Key state variables in this process include the liquid level in the mixing tank, the temperatures of the individual input streams, and the temperature of the mixed output stream. These variables encapsulate the essential physical properties of the system, providing a foundation for accurate modeling and control.

The state vector at time step $k$ is defined as \begin{equation} s_k = \begin{bmatrix} h_k & T_k & h^{\text{error}}_k & T^{\text{error}}_k & h^{\text{setpoint}}_k & T^{\text{setpoint}}_k \end{bmatrix}^\top \label{eq:state_vector} \end{equation}
where $h_k$ and $T_k$ denote the current water height and temperature, respectively; $h^{\text{error}}_k$ and $T^{\text{error}}_k$ represent the corresponding tracking errors; and $h^{\text{setpoint}}_k$ and $T^{\text{setpoint}}_k$ denote the desired water-height and temperature setpoints.

The action variables for a liquid thermal mixing process define the set of actions that the agent can take to control the system. The action vector $a^{\mathrm{SAC}}_k $ is defined as
\begin{equation} \label{eq:action_vec}
a^{\mathrm{SAC}}_k = 
\begin{bmatrix} 
a^{\mathrm{hot}}_k & a^{\mathrm{cold}}_k & a^{\mathrm{output}}_k \end{bmatrix}^\top \in [0,1]^3
\end{equation}
where $a^{\mathrm{hot}}_k, a^{\mathrm{cold}}_k , a^{\mathrm{output}}_k  $ represent
the action of the hot water valve, 
the action of the cold water valve, and
the action of the output water valve, respectively. These actions govern the flow rates of hot water, cold water, and mixed output. By adjusting these valve settings, the system can dynamically control the thermal mixing process, aiming to achieve the desired output level and temperature while maintaining stability and efficiency.

To ensure that the control system meets its performance criteria, it is essential to evaluate the effectiveness of the existing control strategy. In the context of reinforcement learning, this involves implementing a penalty evaluation system. Actions that lead to unfavorable results are penalized with higher penalties, while actions that result in better outcomes receive lower penalties. Given the specifics of the water thermal mixing process, the following penalty $r_{k}$ is designed:
\begin{equation}\label{eq:rl_reward}
r_{k} = -c^{\mathrm{SAC}}_1  |h_k - h^\mathrm{setpoint}| - c^{\mathrm{SAC}}_2  |T _k- T^\mathrm{setpoint}|
\end{equation}
where $c^{\mathrm{SAC}}_1$ and $c^{\mathrm{SAC}}_2$ are weighting factors that adjust the influence of the water level and temperature errors, respectively. It is designed based on the error between the current water level and the target water level. The larger the error, the greater the penalty, which drives the controller to reduce the deviation and maintain the water level near the set target. Similarly, as the error between the current water temperature and the target temperature increases, the penalty also increases, pushing the controller to adjust the water temperature to achieve the desired control goal.

In this paper, the actor network $\pi_{\theta}$ and the critic networks $Q_{w_{1}}$ and $Q_{w_{2}}$  use a multilayer, fully connected neural network. The input of the policy network is the state, and the output is the action probability distribution function. The input of the critic network is the state, and the output is the value of the state. ReLU was used as the activation function. To ensure stable learning and prevent vanishing gradients, the algorithm incorporates maximum entropy reinforcement learning, which encourages exploration by maximizing both the expected reward and the policy entropy. This mechanism prevents the policy from prematurely converging to a deterministic strategy, thereby maintaining diverse action choices and ensuring effective gradient updates. Additionally, Twin Q-Networks ($Q_{w_{1}}$, $Q_{w_{2}}$) are employed to mitigate overestimation bias by maintaining two separate Q-value estimates and using the minimum of the two during updates. This strategy improves the stability of value estimation and enhances learning efficiency.

\subsection{NMPC}
This subsection provides a brief overview of NMPC. The fundamental principle of NMPC is to use a process model to predict the system’s output at each time step. Based on these predictions, NMPC computes the optimal control sequence that minimizes a predefined objective function over a receding time horizon. However, only the first control action from the sequence is implemented, after which the optimization is recalculated at each time step. This approach allows NMPC to deliver more robust closed-loop control performance compared to traditional control methods.

In this study, we propose an NMPC-based control strategy to regulate both the water level and temperature in a storage tank, driving the water level and temperature toward their desired setpoints. The system comprises hot water valves, cold water valves, and output valves, which serve as control inputs for adjusting the tank's inflow and outflow. By utilizing NMPC, the controller dynamically optimizes the valve operations while considering system nonlinearities and operational constraints, ultimately enhancing process stability and efficiency.

At current time step $k$, the NMPC controller solves the following optimal control problem over the prediction horizon of length $N$:
\begin{equation}\label{eq:NMPC_prob}
    \min_{\{u^{\mathrm{NMPC}}_j\}_{j=k}^{k+N-1}} \sum_{j=k+1}^{k+N} \left[ c^{\mathrm{NMPC}}_1 (h_j - h^{\mathrm{setpoint}})^{2} + c^{\mathrm{NMPC}}_2 (T_j - T^{\mathrm{setpoint}})^{2} \right]
\end{equation}
subject to the system dynamics~\eqref{eq:h_k} and~\eqref{eq:temp_dynamics}, and the operational constraints:
\begin{align}
    h^{\min} \leq h_j \leq h^{\max}, \quad & T^{\min} \leq T_j \leq T^{\max}, \quad \forall j \in \{k+1, \ldots, k+N\} \label{eq:state_bounds} \\
    u^{\min} \leq u^{\mathrm{NMPC}}_j \leq u^{\max}, \quad & \forall j \in \{k, \ldots, k+N-1\} \label{eq:input_bounds}
\end{align}
where $h^{\min}$ and $h^{\max}$ are the minimum and maximum  water heights, respectively; $T^{\min}$ and $T^{\max}$ are the minimum and maximum water temperatures, respectively; and  $u^{\min}$ and $u^{\max}$ are the lower and upper bounds of the control signal.
According to the receding horizon principle, the optimal action  at the current step $k$, denoted by $u_k^{\mathrm{NMPC}}$, is applied to the system.

\subsection{Adaptive NMPC-SAC scheme}

\begin{figure}
\centering
\includegraphics[width=1\linewidth,height=6cm]{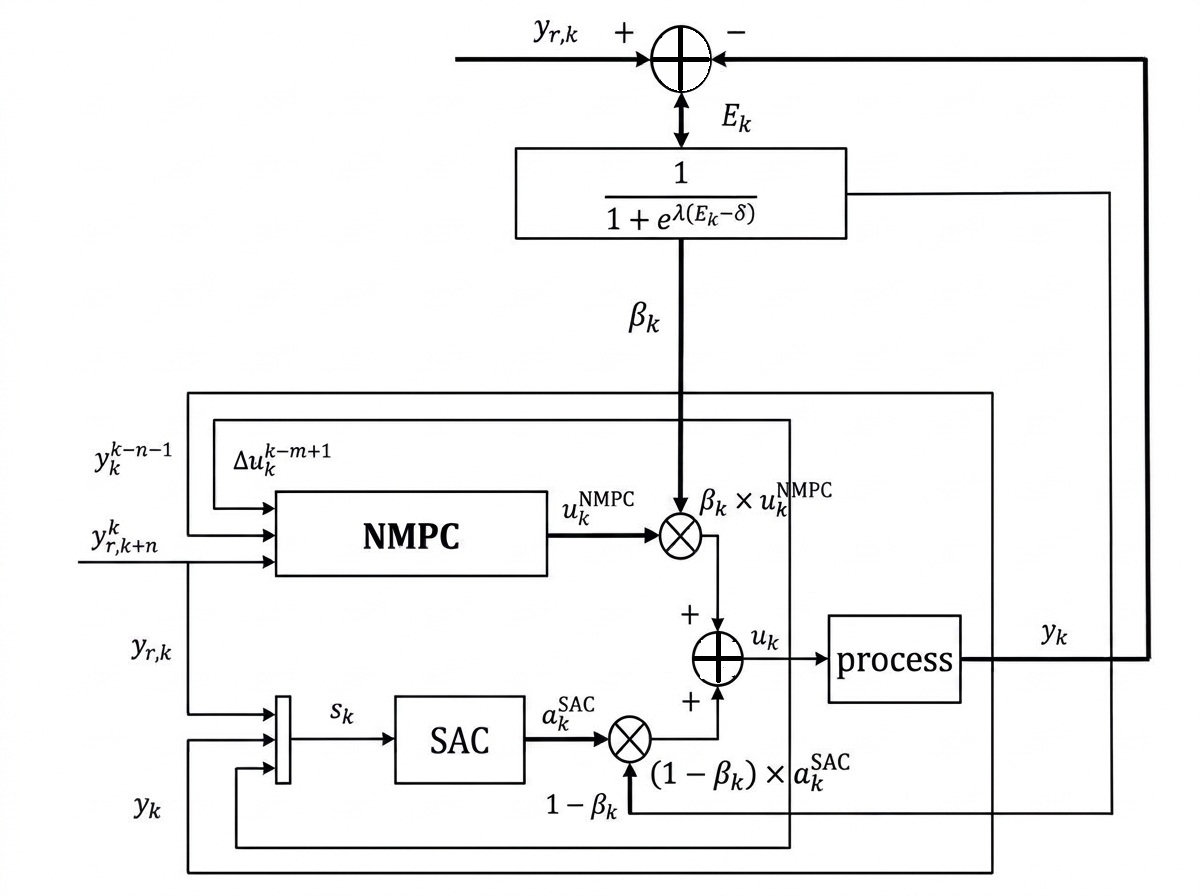}
  \caption{\label{fig:Algorithm_Structure} Proposed adaptive NMPC-SAC scheme.}
\end{figure}

Fig.~\ref{fig:Algorithm_Structure} shows
the block diagram of the adaptive NMPC-SAC scheme.
The entire control system consists of two parallel control loops: one is the NMPC loop and the other is the SAC control loop. During training, the control outputs of NMPC $u^{\text{NMPC}}_k$ are merged with the action outputs of the actor network $a^{\text{SAC}}_{k}$ to enhance SAC's decision-making capability. 
The control action $u_{k}$ of the adaptive NMPC-SAC is defined as
\begin{equation}\label{eq:u_k}
u_{k} = \beta_{k} \times u^{\text{NMPC}}_k+(1-\beta_{k}) \times a^{\text{SAC}}_{k}
\end{equation}
where  $\beta_{k}$ is dynamically adjusted
based on a relative difference $E_{k}$ between the current system state and the target.

In this study, 
 $E_{k}$ is designed as
\begin{equation}\label{eq:E_k}
E_{k} = \frac{|h_k - h^\mathrm{setpoint}|}{h^\mathrm{setpoint}}
\end{equation}
 which is primarily based on the water level error because temperature dynamics exhibit significant thermal inertia and change too slowly to provide an effective feedback signal for short-term transient control adjustments. Specifically, liquid level responds rapidly to valve actions via direct mass conservation, capturing immediate operational shifts, whereas thermal mixing processes evolve at a much slower time scale. Utilizing this fast hydraulic response as the switching trigger ensures prompt adaptation during dynamic phases, while overall multivariable regulation for both level and temperature is concurrently optimized in~\eqref{eq:rl_reward} and~\eqref{eq:NMPC_prob}.

To ensure a smooth transition between 0 and 1, the
weight $\beta_{k}$ in~\eqref{eq:u_k} is computed by a sigmoid function of $E_{k}$:
\begin{equation}\label{eq:beta_k}
\beta_{k} = \frac{1}{1+e^{\lambda(E_{k}-\delta)}}
\end{equation}
where $\lambda$ controls the steepness of the curve and $\delta$ determines the inflection point. When the error is smaller than the $\delta$, the control influence of NMPC increases, leading to stronger system guidance.
A smaller error indicates that the system is approaching a steady state, where NMPC is expected to dominate and provide smoother and more predictable control behavior. Conversely, when the error is greater than the $\delta$, the influence of SAC becomes dominant, enabling more adaptive control in high-error situations. A larger error suggests that the system requires a faster dynamic response, making SAC more suitable for rapid adjustments. This adjustment of $\beta_{k}$ enables smoother adaptation to error variations, preventing excessive fluctuations while effectively balancing the influence of NMPC and SAC.

Algorithm~\ref{alg:Adaptive_NMPC_SAC} summarizes the overall adaptive NMPC-SAC control and learning framework. 
The target Q-value $y_i$ is calculated as
\begin{equation}\label{eq:target_Q}
            y_i = r_i + \gamma (1 - d_i) \left( \min_{j=1,2} Q_{w_j^-}(s_{i+1}, a_{i+1}) - \alpha \log\pi_{\theta}(a_{i+1}|s_{i+1}) \right), \quad a_{i+1} \sim \pi_{\theta}(\cdot|s_{i+1}).
\end{equation}
The Bellman error $L_Q(w_j)$ is defined as
\begin{equation}\label{eq:Bellman_error}
            L_Q(w_j) = \frac{1}{N_{ \mathrm{B} }} \sum_{i=1}^{N_{ \mathrm{B} }} \left( Q_{w_j}(s_i, u_i) - y_i \right)^2, \quad j \in \{1, 2\}
\end{equation}
The policy loss $L_{\pi}(\theta)$ is defined as
\begin{equation}\label{eq:policy_loss}
           L_{\pi}(\theta) = \frac{1}{N_{ \mathrm{B} }} \sum_{i=1}^{N_{ \mathrm{B} }} \left( \alpha \log\pi_{\theta}(a_i|s_i) - \min_{j=1,2} Q_{w_j}(s_i, a_i) \right), \quad a_i \sim \pi_{\theta}(\cdot|s_i).
\end{equation}
    Finally, the update rule for the target critics
    is
  \begin{equation}\label{eq:target_critic_update}
            w_j^- \leftarrow \tau w_j + (1-\tau)w_j^-, \quad j \in \{1, 2\}.
        \end{equation}

At each control step of Algorithm~\ref{alg:Adaptive_NMPC_SAC}, the controller generates candidate inputs from SAC and NMPC, adaptively blending them based on tracking error once the initial exploration warm-up phase is complete (Lines~6--13). The blended action is applied to the physical process, and the resulting transition tuple is stored in the experience replay buffer $\mathcal{D}$ (Lines~14--15). Simultaneously, mini-batches sampled from $\mathcal{D}$ are utilized to train the SAC critic and actor networks via off-policy gradient updates (Lines~16--20). Consequently, closed-loop real-time control execution and data-driven policy optimization operate concurrently within an integrated framework.

The proposed adaptive NMPC-SAC framework combines the constraint-handling capabilities of NMPC with the learning and adaptation capabilities of SAC. State and input constraints are enforced through the NMPC optimization problem, which explicitly incorporates the operational limits of the system. In addition, SAC actions are restricted to the admissible control range before being applied to the plant. As a result, the adaptive blending strategy preserves physical actuator limits and maintains feasible control actions throughout operation. 

From a stability perspective, the proposed approach relies on the stabilizing properties of the NMPC controller while using SAC to improve control performance under varying operating conditions. The adaptive weighting mechanism increases the influence of NMPC as the system approaches the desired operating point, thereby preserving the stabilizing behavior of the model-based controller near equilibrium. Under the standard assumptions of recursive feasibility, bounded control actions, and nominal closed-loop stability of NMPC, robust MPC theory indicates that bounded controller adaptations lead to bounded state trajectories and bounded tracking errors \cite{Mayne2000,Rawlings2022,Grune2017}. 
Therefore, the proposed framework is expected to maintain bounded closed-loop behavior and satisfy the imposed operational constraints under the assumptions considered.

\begin{algorithm}
\caption{Adaptive NMPC-SAC Control and Learning Framework}
\label{alg:Adaptive_NMPC_SAC}
\begin{algorithmic}[1]
\State Initialize actor $\pi_{\theta}$ and critic networks $Q_{w_1}, Q_{w_2}$
\State Initialize target critics $w_1^- \leftarrow w_1$, $w_2^- \leftarrow w_2$, and replay buffer $\mathcal{D}$
\For{episode $e = 1, 2, \ldots$}
    \State Reset environment and receive initial state $s_0$
    \For{time step $k = 0, 1, 2, \ldots$}
        \Statex \quad \textbf{// Control Action Generation}
        \State Sample candidate action from policy: $a_k^{\text{SAC}} \sim \pi_{\theta}(\cdot|s_k)$, mapped to physical bounds
        \If{$e < E_{\mathrm{warmup}}$}
            \State Set control action to pure RL: $u_k \leftarrow a_k^{\text{SAC}}$
        \Else
            \State Obtain optimal NMPC action $u^{\text{NMPC}}_k$ by solving~\eqref{eq:NMPC_prob}
            \State Compute normalized error $E_k$ and adaptive weighting $\beta_k$ via~\eqref{eq:E_k}--\eqref{eq:beta_k}
            \State Compute blended control action $u_k$ via~\eqref{eq:u_k}
        \EndIf
        
        \Statex \quad \textbf{// Environment Interaction}
        \State Apply $u_k$ to the process; observe reward $r_k$, next state $s_{k+1}$, and terminal flag $d_k$
        \State Store transition $(s_k, u_k, r_k, s_{k+1}, d_k)$ in replay buffer $\mathcal{D}$
        
        \Statex \quad \textbf{// SAC Off-Policy Optimization}
        \State Sample mini-batch $\{(s_i, u_i, r_i, s_{i+1}, d_i)\}_{i=1}^N$ from $\mathcal{D}$
        \State Compute target Q-value via~\eqref{eq:target_Q}
        \State Update critics by minimizing the Bellman error in~\eqref{eq:Bellman_error}  
        \State Update actor policy by minimizing the policy loss in~\eqref{eq:policy_loss}
        \State Soft-update the target critics via~\eqref{eq:target_critic_update}
    \EndFor
\EndFor
\end{algorithmic}
\end{algorithm}

\section{Experiment and Result}
To evaluate the effectiveness of the algorithm proposed in this paper for controlling the mixing liquid level and temperature, this section conducts tests in a water-thermal mixing process environment. The performances of the proposed algorithm are compared with various RL algorithms, as well as traditional PID and NMPC methods. 

The parameters used in the environment are listed in Table~\ref{tab:Parameters}, while the hyper-parameters for NMPC-SAC, SAC, and adaptive NMPC-SAC are provided in Table~\ref{tab:SAC}. Table~\ref{tab:DDPG_DQN} summarize the hyperparameters for the DDPG and DQN algorithms. Table~\ref{PID} presents the PID controller parameters tuned via the Ziegler-Nichols method, a widely used empirical technique that relies on system response characteristics. The sampling period in~\eqref{eq:v_k} was set to $\Delta t=1$ second ~\cite{sampling1,sampling2,sampling3,sampling4}. The three actions in~\eqref{eq:action_vec}
are applied via a zero-order hold with a duration of
5 seconds.

To demonstrate how effectively the three controllers manage the mixing water level and temperature, the water height is initially set to 3 m. The level set point will remain at 5 m for the first 600 seconds, after which it will be lowered to 3 m from 600 to 1200 seconds. Meanwhile, the water temperature begins at 25$^{\circ}$C. The set point for temperature will be maintained at 40$^{\circ}$C until 600 seconds, followed by an increase to 60$^{\circ}$C from 600 to 1200 seconds.

\begin{table}[H]
\caption{Parameters used in the tank simulator.}
\label{tab:Parameters}
\centering
\fontsize{7pt}{9pt}\selectfont
\resizebox{0.9\columnwidth}{!}{%
\begin{tabular}{|c|c|c|}
    \hline
    \textbf{Parameter} & \textbf{Description} & \textbf{Value}  \\
    \hline
    $g$ in \eqref{eq:v_out}& Acceleration of gravity  & $9.81 \, \mathrm{m/s^{2}}$\\
    \hline
    $r_{\text{bottom}} $ in \eqref{eq:h_k}& Radius of the tank's base area  & $10 \, \mathrm{m}$\\
    \hline
    $A^\mathrm{pipe}$ in \eqref{eq:v_out}& Area of the outlet pipe  & $  0.5^{2} \pi \, \mathrm{m^{2}}$\\
    \hline
    $a^{\mathrm{hot}}_k$ in \eqref{eq:v_hot}& Action of hot water valve  & $[0 , 1]$ \\
    \hline
    $a^{\mathrm{cold}}_k$ in \eqref{eq:v_cold}& Action of cold water valve  & $[0 , 1]$ \\
    \hline
    $a^{\mathrm{output}}_k$ in \eqref{eq:v_out}& Action of output valve  & $[0 , 1]$ \\
    \hline
    $q^{\mathrm{inflow}}_k$  in \eqref{eq:v_hot}  & Variation of system water inflow over time& $0.7 \text{–} 2 \, \mathrm{m^{3}/s}$   \\
    \hline
    $T^\mathrm{hot}$ in \eqref{eq:temp_dynamics}& Temperature of hot water  & $90 ^\circ\text{C}$\\
    \hline
    $T^\mathrm{cold}$ in \eqref{eq:temp_dynamics} & Temperature of cold water & $25 ^\circ\text{C}$\\
    \hline
    $T_k$ in \eqref{eq:temp_dynamics} & Temperature of the water tank &  $0$--$100\,^\circ\mathrm{C}$\\
    \hline
    $h_k$ in \eqref{eq:h_k} & Water level of the tank  & $0$--$8\,\mathrm{m}$ \\
    \hline
$(c^{\mathrm{SAC}}_1,c^{\mathrm{SAC}}_2)$ in \eqref{eq:rl_reward}  &
    Weighting factors for SAC & $(1,0.01)$\\
     \hline
$(c^{\mathrm{NMPC}}_1,c^{\mathrm{NMPC}}_2)$ in~\eqref{eq:NMPC_prob}  &
Weighting factors for NMPC & $(5,0.01)$\\
 \hline
    $\lambda$ in \eqref{eq:beta_k}& Steepness of the sigmoid curve  & 20 \\
    \hline
    $\delta$ in \eqref{eq:beta_k}& Inflection point of the sigmoid  & 0.1 \\
    \hline
\end{tabular}%
}
\end{table}

\begin{table}[H]
\caption{Hyperparameters of the SAC-based control methods.}
\label{tab:SAC}
\centering
\fontsize{9pt}{11pt}\selectfont
\resizebox{0.9\columnwidth}{!}{%
\begin{tabular}{|c|c|}
    \hline
    \textbf{Hyperparameter}  & \textbf{Value}  \\
    \hline
     Learning rate of actor & $1\times10^{-4}$\\
    \hline
     Learning rate of critic & $1\times10^{-4}$\\
    \hline
    Target network update rate $\tau$ in \eqref{eq:target_critic_update}  & $0.05$\\
    \hline
      Discount factor $\gamma$  in~\eqref{eq:target_Q} & $0.99$\\
    \hline
     Layer 1 units & $256$ \\
    \hline
  Layer 2 units & $256$ \\
    \hline
    Layer 3 units & $256$ \\
    \hline
     Batch size $N_{ \mathrm{B} }$ in~\eqref{eq:Bellman_error} & $256$  \\
    \hline
    Learning rate of entropy & $1\times10^{-4}$\\
    \hline
\end{tabular}%
}
\end{table}

\begin{table}[H]
\caption{Hyperparameters used in the DDPG and DQN algorithms.}
\label{tab:DDPG_DQN}
\centering
\resizebox{0.9\columnwidth}{!}{%
\begin{tabular}{|c|c|c|}
    \hline
    \textbf{Hyper-parameters} & \textbf{DDPG Value} & \textbf{DQN Value} \\
    \hline
    Actor learning rate & $1\times10^{-4}$ & --- \\
    \hline
    Critic learning rate  & $1\times10^{-4}$ & --- \\
    \hline 
    Q-network learning rate & --- & $1\times10^{-4}$ \\
    \hline
    Target network update rate & 0.01 & 0.05 \\
    \hline
    Discount factor& 0.99 & 0.99 \\
    \hline
    Layer 1 units & 256 & 256 \\
    \hline
    Layer 2 units & 256 & 256 \\
    \hline
    Batch size & 512 & 1024 \\
    \hline
    Standard deviation of OU noise & 0.1 & — \\
    \hline
    Initial epsilon & — & 1.0 \\
    \hline
    Final epsilon & — & 0.01 \\
    \hline
\end{tabular}%
}
\end{table}

\begin{table}[H]
\caption{Parameters used in the PID.}
\label{PID}
\centering
\resizebox{0.9\columnwidth}{!}{%
\begin{tabular}{|c|c|c|}
    \hline
    \textbf{Parameter} & \textbf{PID Gains for Level} & \textbf{PID Gains for Temperature}  \\
    \hline
    $K_{\text{P}}$ & 1 &  1.2 \\
    \hline
    $K_{\text{I}}$ & 0.1 & 0.05 \\
    \hline
    $K_{\text{D}}$ & 0.0625 & 0.03125 \\
    \hline
\end{tabular}
}
\end{table}

\subsection{SAC Training}

\begin{figure}[H]
\centering
\includegraphics[width=1\linewidth,height=7cm]
{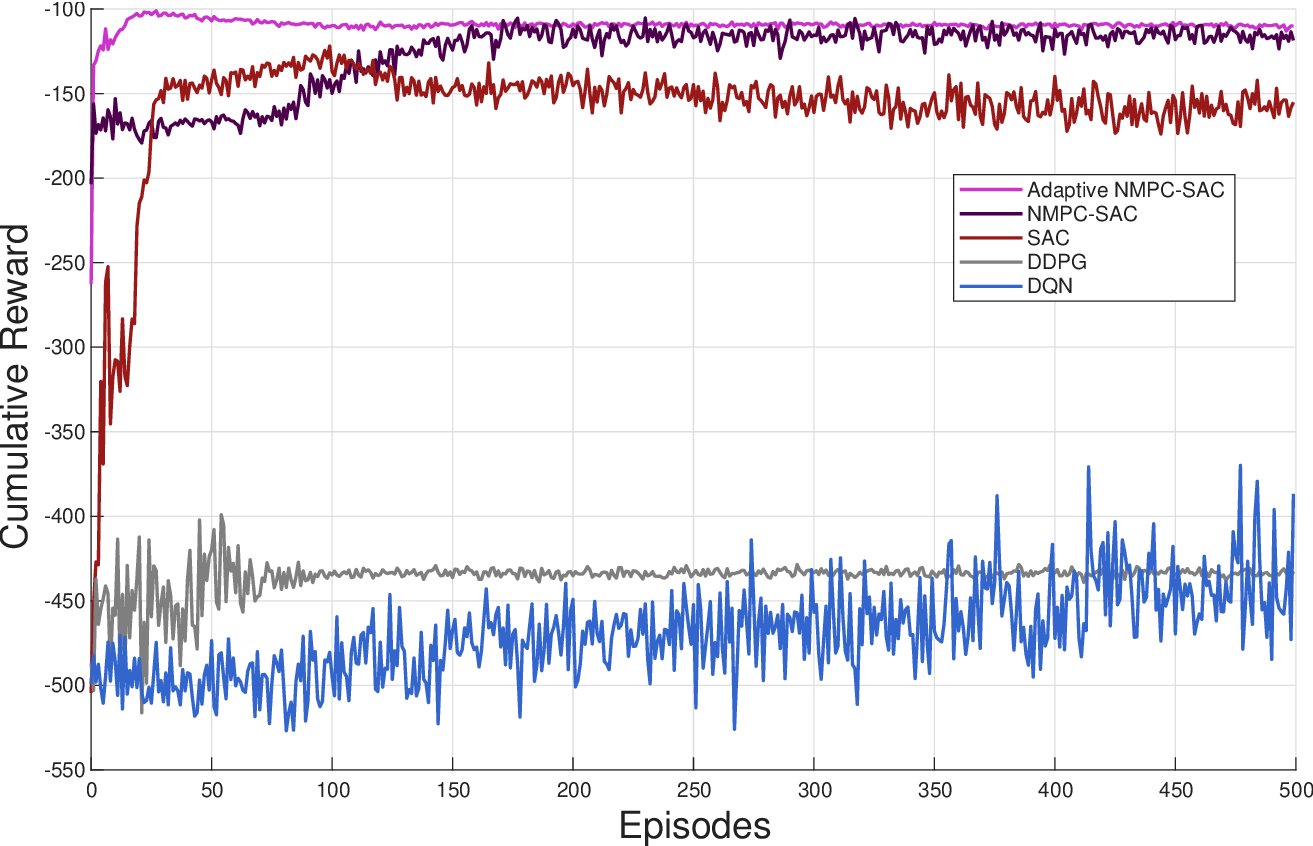}
\caption{\label{fig:learning_curve}Learning curves of the evaluated controllers during training.}
\end{figure}

Fig.~\ref{fig:learning_curve} compares the learning curves of NMPC-SAC, SAC, DDPG,  DQN, and adaptive NMPC-SAC. The adaptive NMPC-SAC controller attains the highest cumulative reward and reaches a stable reward level within the fewest training episodes. The NMPC-SAC controller achieves the second-highest reward, followed by SAC and DDPG. In contrast, the DQN controller exhibits substantially lower rewards and larger fluctuations throughout training. These results indicate that incorporating NMPC into SAC improves reward attainment and learning efficiency, while the adaptive weighting mechanism further enhances training stability and reward quality.

\begin{figure}[htbp]
    \centering
    \includegraphics[width=1\textwidth]{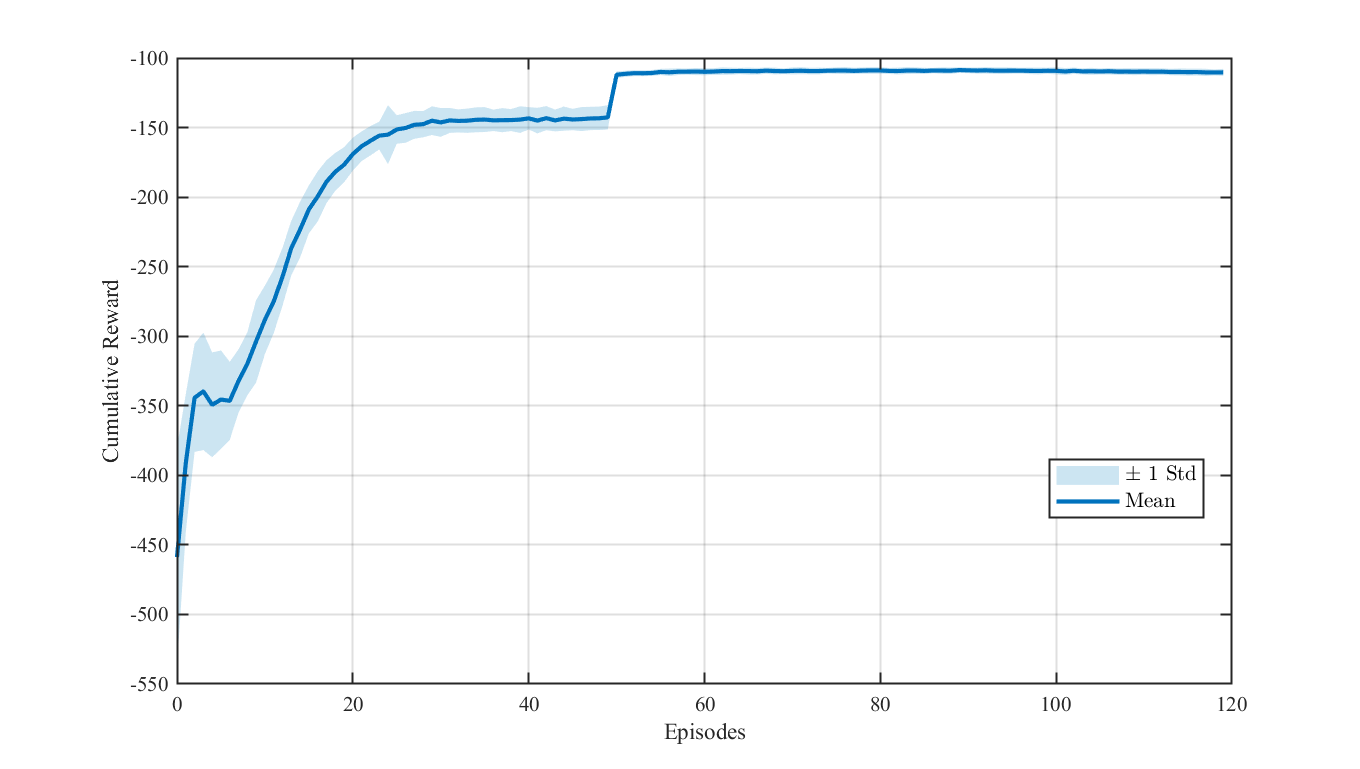} 
    \caption{\label{fig:reward_convergence}
    Mean cumulative reward and its variability across 50 independent training runs with different random seeds. }
\end{figure}

To further evaluate the reproducibility of the proposed method with respect to random initialization, we conducted 50 independent training runs using 50 different random seeds (ranging from 1 to 50). Fig.~\ref{fig:reward_convergence} illustrates the learning dynamics across these runs by presenting the mean cumulative reward and the corresponding $\pm$1 standard deviation band over the training episodes. The mean cumulative reward increases rapidly from an initial value of approximately $-460$ and converges within the first 50 episodes. Thereafter, it remains relatively stable at a high-performance plateau of approximately $-110$ (consistent with the result in Fig.~\ref{fig:learning_curve}), with a narrow standard deviation band. This limited variability across independent runs demonstrates the robustness of the proposed hybrid architecture to random initialization and indicates its ability to achieve consistent learning performance without training divergence.

\subsection{Performance Evaluation}

\begin{figure*}[h]
    \hspace{-2cm}
\includegraphics[width=17cm]{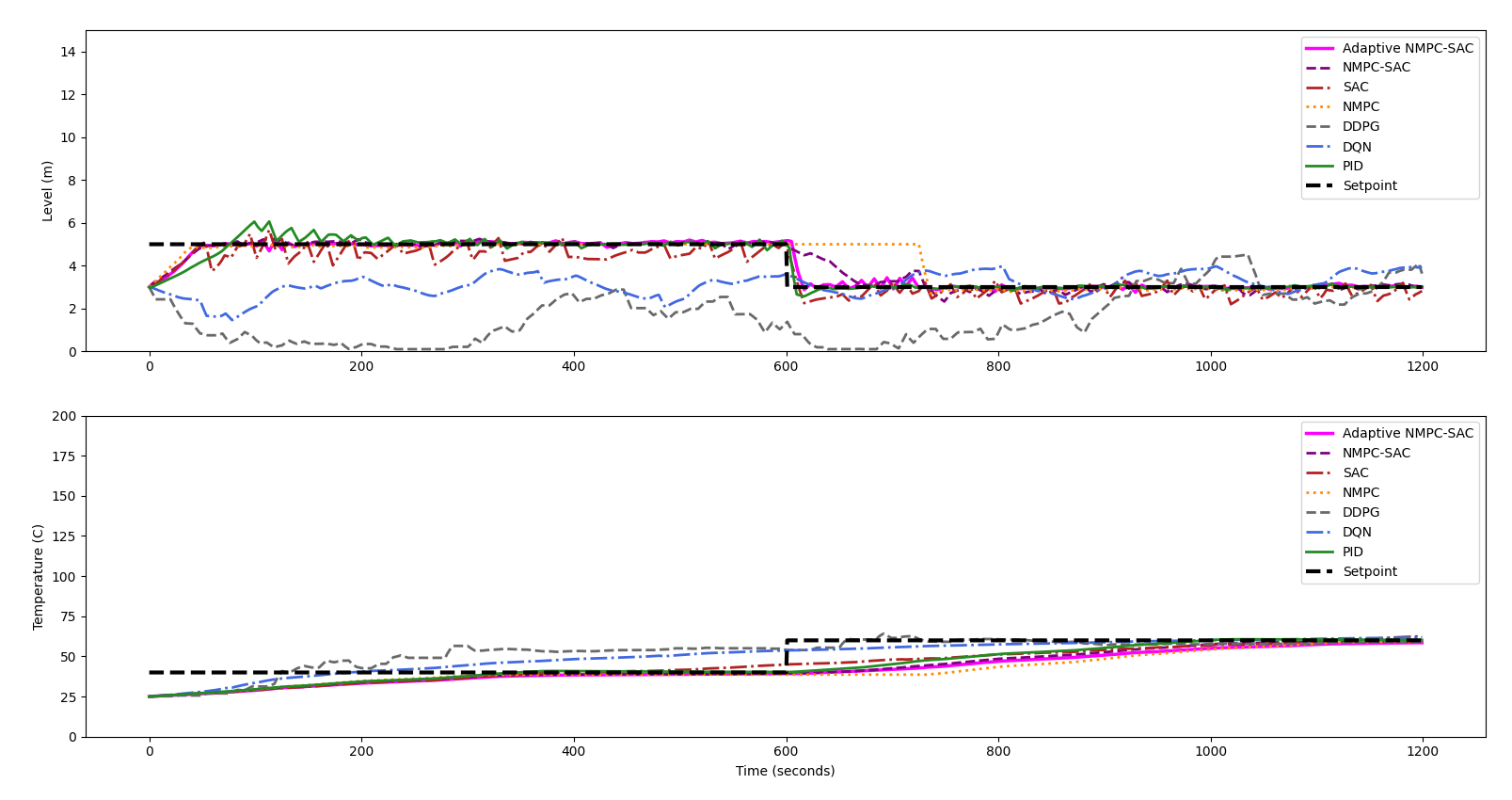}
    \caption{\label{fig:performance} Performance of algorithms for water thermal mixing process.}
\end{figure*}

% What happened? (Observation) -> Why did it happen? (Explanation)-> How much better was it? (Verification)

% Observation 

Fig.~\ref{fig:performance} illustrates the closed-loop responses of the evaluated controllers in the water thermal mixing process. Traditional NMPC exhibits stable water-level and temperature regulation with relatively smooth responses; however, its temperature tracking is slower than that of adaptive NMPC-SAC, resulting in a noticeable lag following setpoint changes. SAC provides acceptable water-level control but exhibits significant steady-state oscillations and poorer temperature regulation performance. Similarly, DQN and DDPG struggle to maintain satisfactory steady-state performance, particularly in the temperature channel, where larger oscillations and transient deviations are observed. 

By adaptively coordinating NMPC and SAC, the proposed adaptive NMPC-SAC achieves fast responses to setpoint changes while maintaining stable steady-state behavior. Compared with NMPC, it responds more rapidly during transients, whereas compared with SAC, it substantially reduces oscillations and improves overall tracking performance. The PID controller also demonstrates stable tracking performance; however, its transient responses exhibit larger overshoot than adaptive NMPC-SAC.

\begin{figure}[H]
\centering
\includegraphics[width=0.8\linewidth]{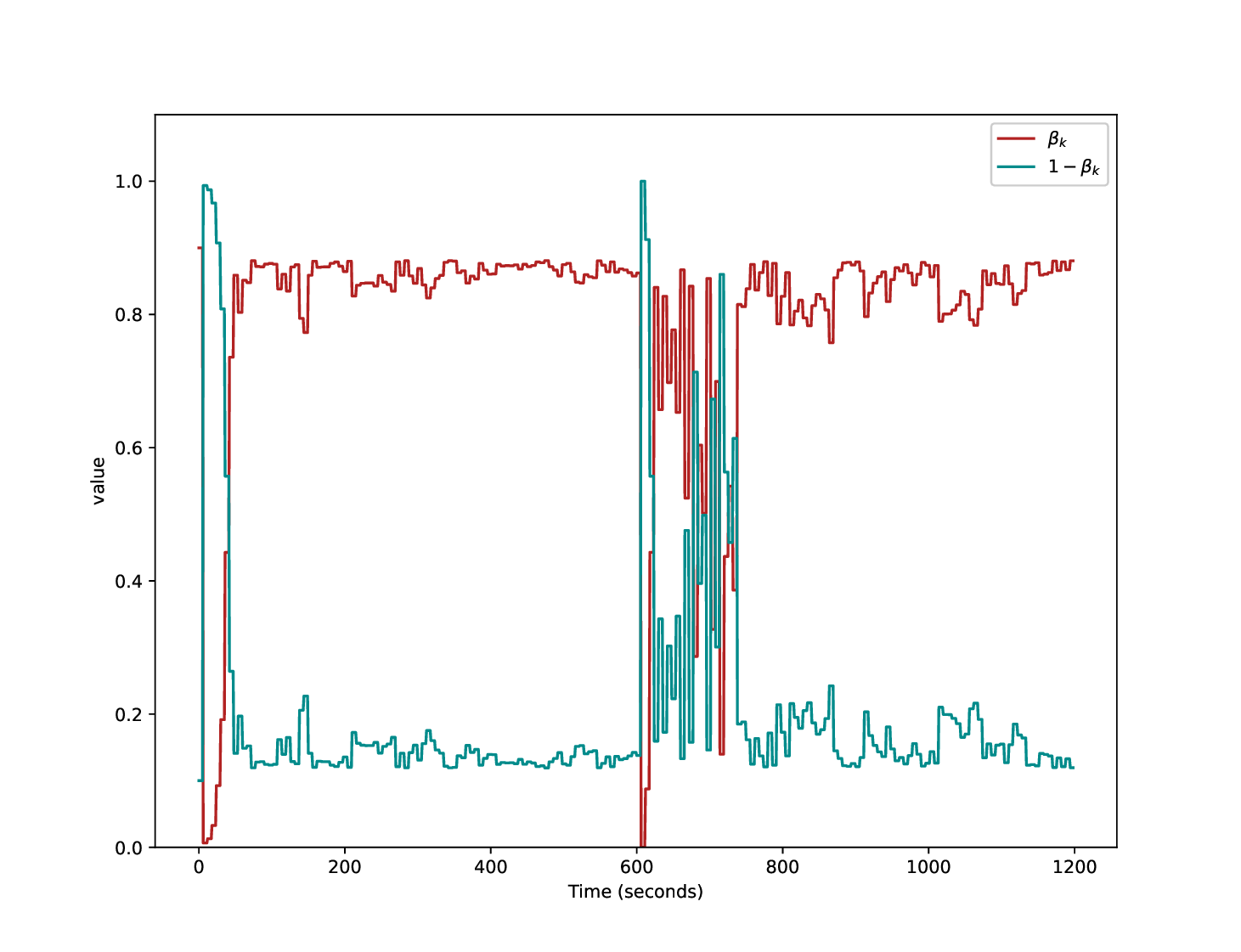}
\caption{\label{fig:weight_parameters_sigmod}  
Dynamic trajectory of the weighting parameter \(\beta_k\)
in the proposed adaptive NMPC-SAC framework.}
\end{figure}

% Explanation

Fig.~\ref{fig:weight_parameters_sigmod} illustrates the evolution of the weighting parameter $\beta_k$ in the proposed adaptive NMPC-SAC framework. When the tracking error is large, $\beta_k$ decreases, increasing the contribution of SAC and enabling faster adaptation to changing operating conditions. As the error diminishes, $\beta_k$ gradually increases, shifting greater authority to NMPC to improve stability and reduce steady-state oscillations. A similar adjustment occurs following the setpoint change at approximately 600~s. These results confirm that the adaptive weighting mechanism operates as intended, dynamically balancing responsiveness and stability according to the current control objective.

% Verification  
To quantitatively assess the resulting control performance, Table~\ref{tab:performance} summarizes the mean absolute percentage error (MAPE), settling time, and overshoot achieved by the evaluated controllers, where ``NRSS'' indicates that the system did not reach a steady state and ``0\%'' temperature overshoot indicates that the response did not exceed the target value. The results show that adaptive NMPC-SAC provides the most balanced performance among the evaluated methods. It achieves the lowest water-level MAPE and the shortest water-level settling time while maintaining low overshoot in both control channels. Although its temperature MAPE is slightly higher than that of PID, it eliminates temperature overshoot and exhibits a more stable transient response. 

The NMPC-SAC controller delivers performance comparable to that of adaptive NMPC-SAC but with slightly higher tracking errors, longer settling times, and larger water-level overshoot. In contrast, the SAC, DDPG, and DQN controllers exhibit comparatively weaker control performance. The SAC controller achieves moderate tracking accuracy but fails to reach a steady state in the water-level channel. The DDPG and DQN controllers exhibit substantially larger tracking errors and also fail to maintain stable water-level regulation.

Traditional NMPC achieves the lowest water-level overshoot among the compared methods; however, its temperature response settles more slowly than that of adaptive NMPC-SAC. The PID controller provides accurate tracking of both water level and temperature, particularly in terms of temperature MAPE, but exhibits considerably larger overshoot than adaptive NMPC-SAC.

\begin{table*}[t] \caption{Average tracking accuracy (MAPE), settling time, and overshoot achieved by the evaluated controllers.} \label{tab:performance} 
\centering \fontsize{9pt}{11pt}\selectfont \renewcommand{\arraystretch}{1.15} 
\begin{tabular}{lcccccc} \hline \multirow{2}{*}{Controller} & \multicolumn{2}{c}{MAPE (\%)} & \multicolumn{2}{c}{Settling Time (s)} & \multicolumn{2}{c}{Overshoot (\%)}\\ \cline{2-7} & Level & Temp. & Level & Temp. & Level & Temp.\\ \hline Adaptive NMPC-SAC & \textbf{2.79} & 14.20 & \textbf{89} & 383 & 2.74 & \textbf{0}\\ NMPC-SAC & 8.91 & 14.48 & 320 & 398 & 3.72 & \textbf{0}\\ SAC & 7.10 & 19.73 & NRSS & 513 & 5.96 & \textbf{0}\\ DDPG & 61.19 & 16.17 & NRSS & 696 & \textbf{0} & 41.37\\ DQN & 25.43 & 13.98 & NRSS & NRSS & 20.19 & 13.86\\ NMPC & 8.95 & 26.99 & 148 & 392 & 1.65 & \textbf{0}\\ PID & 3.95 & \textbf{10.99} & 549 & \textbf{317} & 21.29 & 1.76\\ \hline 
\end{tabular} 
\end{table*}

\subsection{Disturbance Rejection Analysis}

To quantitatively evaluate the disturbance sensitivity of the investigated controllers, a normalized error metric based on the discrete-time $L_2$ norm is adopted. Such energy-based performance measures are widely used in robust control and $L_2$-gain analysis gains to characterize the propagation of disturbance energy to system outputs~\cite{van2000l2}.

This study considers a disturbance signal $d$ injected into the system and the resulting error response $e$. For a given disturbance realization,
the corresponding disturbance-to-error energy ratio $G_{\mathrm{sq}}$   is defined as
\begin{equation} \label{eq:Gsq} 
G_{\mathrm{sq}}:=  \frac{\|e\|_2}{\|d\|_2} = \frac{ \sqrt{ \sum_{k=0}^{N} \left[ \left( \frac{h_k-h^{\mathrm{setpoint}}_k} {h^{\max}-h^{\min}} \right)^2 + \left( \frac{T_k-T^{\mathrm{setpoint}}_k} {T^{\max}-T^{\min}} \right)^2 \right] } }{ \sqrt{ \sum_{k=0}^{N} d_k^2 } }. \end{equation} 
The numerator represents the combined normalized tracking-error energy of the coupled multivariable system, while the denominator represents the energy of the injected disturbance. A smaller value of $G_{\mathrm{sq}}$ therefore indicates lower disturbance sensitivity and improved disturbance-rejection performance under the considered disturbance scenario.

In \eqref{eq:Gsq}, the tracking errors are normalized by their operating ranges, $h^{\max}-h^{\min}=8$~m and $T^{\max}-T^{\min}=100^{\circ}\mathrm{C}$, as specified in Table~\ref{tab:Parameters}, to account for the different physical units and numerical scales of the controlled variables.
A square-wave disturbance with an amplitude of $\pm 0.05$~m and a period of 10~s was injected into the water-level channel throughout the 1200-s simulation horizon, yielding a discrete-time $L_2$ norm of $\|d\|_2=1.7321$. Such a disturbance repeatedly excites the system through alternating positive and negative perturbations, thereby generating frequent transient responses and recovery events~\cite{ding2006asymptotic}. The disturbance was applied to the water-level subsystem because process uncertainties in thermal-mixing tanks are more commonly associated with hydraulic fluctuations. Due to the coupling between the hydraulic and thermal dynamics, disturbances in the water-level channel can influence both water-level and temperature tracking performance.

\begin{table}[htbp] 
\centering \caption{Disturbance-to-error energy ratios for comparable controllers.\label{tab:l2_gain_results}}  \vspace{0.2cm} {\fontsize{12}{14}\selectfont 
\begin{tabular}{lc} 
\toprule \textbf{Control Method} & \textbf{$G_{\mathrm{sq}}$} \\ \midrule 
PID & 1.752 \\ 
Adaptive NMPC-SAC & 2.079 \\ 
SAC & 2.193 \\ 
NMPC-SAC & 2.567 \\ 
NMPC & 2.777 \\ 
DQN & 7.020 \\ 
DDPG & 8.050 \\
\bottomrule 
\end{tabular} } 
\end{table}

Table~\ref{tab:l2_gain_results} summarizes the disturbance-to-error energy ratios under the imposed disturbance scenario. The conventional PID controller achieves the lowest ratio, indicating the strongest disturbance attenuation among the evaluated methods. The proposed adaptive NMPC-SAC attains the second-lowest ratio and substantially outperforms NMPC-SAC, SAC, DQN, and DDPG. Relative to NMPC-SAC, the proposed method reduces the disturbance-to-error energy ratio by approximately 19.01\%, demonstrating that the adaptive tuning mechanism improves disturbance-rejection capability. Although PID achieves a slightly lower ratio, the results in Table~\ref{tab:performance} show that this comes at the cost of considerably larger overshoot. Therefore, the adaptive NMPC-SAC controller provides a more balanced trade-off between disturbance rejection and transient-response performance.

\subsection{Sensitivity Analysis}

A sensitivity analysis was conducted for the proposed adaptive NMPC-SAC framework to evaluate the influence of the inflection-point parameter $\delta$ and the steepness parameter $\lambda$ in the adaptive weighting function $\beta_k$. The parameter ranges were selected as $\delta \in [0.05,0.25]$ and $\lambda \in [5,40]$, resulting in 25 parameter combinations. Table~\ref{tab:sensitivity_analysis} summarizes the resulting water-level and temperature MAPEs.

The simulation results indicate that the adaptive NMPC-SAC maintains consistent control performance across all tested parameter combinations. The water-level MAPE ranges from $3.851\%$ to $5.978\%$, while the temperature MAPE ranges from $13.585\%$ to $15.542\%$, corresponding to variation ranges of only $2.127$ and $1.957$ percentage points, respectively. Overall, even as $\delta$ and $\lambda$ vary within their specified ranges, the control performance remains within a relatively narrow band, demonstrating that the proposed adaptive weighting mechanism exhibits good parameter tolerance. 

A closer examination of the parameter trends reveals that, as $\delta$ increases from $0.05$ to $0.15$, the water-level tracking performance generally improves. The best water-level performance among the tested parameter combinations is achieved at $\delta=0.15$ and $\lambda=40$, yielding a level MAPE of $3.851\%$. In contrast, the lowest temperature MAPE of $13.585\%$ is obtained at $\delta=0.20$ and $\lambda=40$. These results indicate that the parameter settings that provide the best water-level and temperature regulation do not exactly coincide, reflecting the coupled multivariable nature of the control problem. In addition, the influence of $\lambda$ depends on the selected value of $\delta$ and does not exhibit a strictly monotonic trend.

\begin{table}[htbp] \centering \caption{Sensitivity analysis of adaptive NMPC-SAC with respect to $\delta$ and $\lambda$.} \label{tab:sensitivity_analysis} \small \begin{tabular}{cccc} \toprule $\delta$ & $\lambda$ & Level MAPE (\%) & Temp. MAPE (\%) \\ \midrule 0.05 & 5 & 5.332 & 15.023 \\ 0.05 & 10 & 5.498 & 14.876 \\ 0.05 & 20 & 5.978 & 15.542 \\ 0.05 & 30 & 5.805 & 15.399 \\ 0.05 & 40 & 5.898 & 15.141 \\ \midrule 0.10 & 5 & 5.001 & 14.181 \\ 0.10 & 10 & 4.585 & 14.946 \\ 0.10 & 20 & 4.511 & 14.817 \\ 0.10 & 30 & 4.192 & 14.416 \\ 0.10 & 40 & 4.243 & 13.988 \\ \midrule 0.15 & 5 & 4.855 & 14.832 \\ 0.15 & 10 & 4.583 & 14.400 \\ 0.15 & 20 & 4.029 & 13.993 \\ 0.15 & 30 & 3.949 & 13.627 \\ 0.15 & 40 & 3.851 & 13.644 \\ \midrule 0.20 & 5 & 4.719 & 14.701 \\ 0.20 & 10 & 4.421 & 14.239 \\ 0.20 & 20 & 4.326 & 13.942 \\ 0.20 & 30 & 4.249 & 13.789 \\ 0.20 & 40 & 4.141 & 13.585 \\ \midrule 0.25 & 5 & 4.722 & 14.426 \\ 0.25 & 10 & 4.638 & 13.997 \\ 0.25 & 20 & 4.723 & 13.832 \\ 0.25 & 30 & 4.563 & 13.684 \\ 0.25 & 40 & 4.757 & 13.674 \\ \bottomrule \end{tabular} \end{table}

\section{Conclusion}
This study developed an adaptive NMPC-SAC framework for simultaneous water-level and temperature regulation in coupled liquid tank systems. An error-dependent weighting mechanism coordinates the contributions of NMPC and SAC, increasing the influence of NMPC near the setpoint while allowing greater SAC participation during transient operation. 
Simulation results demonstrate that the proposed framework improves tracking accuracy, reduces settling time, and suppresses oscillations compared with the evaluated benchmark controllers. The disturbance-rejection analysis further indicates lower disturbance sensitivity under periodic square-wave perturbations, while the sensitivity analysis shows that the adaptive weighting mechanism maintains consistent performance across a broad range of parameter settings. By combining the constraint-handling capability of NMPC with the learning and adaptation capability of SAC, the proposed approach shows promise as a strategy for multivariable process control in coupled liquid tank systems.

Although the proposed framework demonstrated encouraging performance in simulation, the present study is limited to a model-based thermal-mixing tank environment. Industrial deployment may introduce additional challenges, including measurement noise, actuator nonlinearities, communication delays, unmodeled dynamics, and plant-model mismatch. Therefore, future work will focus on hardware-in-the-loop testing, pilot-scale experimentation, and validation using industrial process-control platforms.

%%%%%%%%%%%

\section*{Declaration of Generative AI and AI-assisted technologies in the writing process}

During the preparation of this work the authors used Gemini and ChatGPT in order to improve the clarity and fluency of the English writing. After using this tool/service, the authors reviewed and edited the content as needed and takes full responsibility for the content of the publication.

\section*{Appendix} 

The temperature dynamics are derived from the conservation of thermal
energy and mass. Assuming a perfectly mixed tank with constant fluid
density and specific heat capacity, the total thermal energy balance
can be expressed as
\begin{equation}
    \frac{d}{dt}\big(V(t)T(t)\big)
    =
    q^{\mathrm{hot}}(t)T^{\mathrm{hot}}
    + q^{\mathrm{cold}}(t)T^{\mathrm{cold}}
    - q^{\mathrm{out}}(t)T(t).
    \label{eq:energy_balance_continuous}
\end{equation}
Applying the product rule to the left-hand side of
\eqref{eq:energy_balance_continuous} gives
\begin{equation}
\begin{aligned}
    V(t)\frac{dT(t)}{dt}
    + T(t)\frac{dV(t)}{dt}
    &=
    q^{\mathrm{hot}}(t)T^{\mathrm{hot}}
    + q^{\mathrm{cold}}(t)T^{\mathrm{cold}} \\
    &\quad - q^{\mathrm{out}}(t)T(t).
\end{aligned}
\label{eq:energy_balance_expanded}
\end{equation}
From mass conservation, the rate of change of the tank volume is
\begin{equation}
    \frac{dV(t)}{dt}
    =
    q^{\mathrm{hot}}(t)
    + q^{\mathrm{cold}}(t)
    - q^{\mathrm{out}}(t).
    \label{eq:volume_balance_continuous}
\end{equation}
Substituting \eqref{eq:volume_balance_continuous} into
\eqref{eq:energy_balance_expanded} and rearranging yields
\begin{equation}
\begin{aligned}
    V(t)\frac{dT(t)}{dt}
    &=
    q^{\mathrm{hot}}(t)\big(T^{\mathrm{hot}}-T(t)\big) \\
    &\quad+
    q^{\mathrm{cold}}(t)\big(T^{\mathrm{cold}}-T(t)\big).
\end{aligned}
\label{eq:temperature_dynamics_continuous}
\end{equation}
Here, the outflow terms cancel because the discharged fluid has
the same temperature as the perfectly mixed fluid remaining in the
tank.
Finally, using the geometric relation
\begin{equation}
    V(t)=\pi r_{\mathrm{bottom}}^2h(t)
\end{equation}
and applying a forward Euler approximation
\begin{equation}\label{eq:sampling_period}
    \frac{dT(t)}{dt}
    \approx \frac{T_{k+1}-T_k}{\Delta t},
\end{equation}
the continuous-time temperature dynamics are discretized to obtain
\eqref{eq:temp_dynamics}.

\bibliographystyle{elsarticle-num}
\bibliography{IEEEbib.bib}
\end{document}